\documentclass[9pt,twocolumn,twoside]{opticajnl}
\journal{opticajournal} 

\setboolean{shortarticle}{true}

\usepackage{lineno}

\title{Monolithic 2-µm Distributed Feedback Laser Based on a Phase-Shift-Engineered Waveguide Bragg Grating in Fluoride Glass}

\author[1,*]{T Toney Fernandez}
\author[1]{Jeswin Jacob}
\author[2]{Ori Henderson-Sapir}
\author[1]{Dale E. Otten}
\author[3]{Heike Ebendorff-Heidepriem}
\author[1]{David Lancaster}
\affil[1]{School of Physics, Chemistry, and Earth Sciences, College of Science, Adelaide University, Mawson Lakes Campus, South Australia - 5095}
\affil[2]{Institute for Photonics, Advanced Sensing and Quantum Technologies (IPAS-QT) and the School of Physics, Chemistry and Earth Sciences, Adelaide University, 5005, SA, Australia}
\affil[3]{School of Physics, Chemistry and Earth Sciences, Adelaide University Adelaide, SA, Australia}

\affil[*]{toney.teddyfernandez@adelaide.edu.au}

\begin{abstract}
We demonstrate a monolithic distributed feedback (DFB) waveguide laser in Ho$^{3+}$-doped fluoride glass operating in the 2~\textmu m wavelength region, building on our previously reported waveguide Bragg grating (WBG) distributed Bragg reflector (DBR) laser. Phase-shift-engineered WBGs were fabricated by ultrafast laser direct writing using a line-by-line technique, with discrete phase shifts of $3\pi$, $5\pi$, and $7\pi$ introduced at the grating centre. DFB lasing was achieved from the $3\pi$ phase-shifted device. Pumped by a 1945~nm Tm$^{3+}$ fiber laser, the device exhibited a lasing threshold of approximately 65~mW and a maximum output power of 37~mW at an incident pump power of 750~mW. Single-frequency operation was verified using a scanning Fabry--P\'erot (FP) interferometer with a free spectral range (FSR) of 1.5~GHz and a finesse of approximately 250.
\end{abstract}

\setboolean{displaycopyright}{false} 

\begin{document}

\maketitle
Laser sources operating in the 2~$\mu$m spectral region have attracted considerable attention owing to their applications in lidar, environmental monitoring, medical diagnostics, free-space optical communications, and nonlinear frequency conversion into the mid-infrared~\cite{Jackson2012, Li2023, Sohail2024}. In particular, single-frequency lasers near 2~$\mu$m are highly desirable for coherent sensing and spectroscopy because of their narrow linewidth, low phase noise, and excellent spectral stability. Distributed feedback (DFB) laser architectures provide an effective means of achieving stable single-longitudinal-mode operation through wavelength-selective Bragg gratings integrated within the gain medium. Compared with conventional Fabry--P\'erot resonators, DFB lasers offer a compact and robust cavity design without requiring external wavelength-selective components~\cite{Lancaster2015,Chin2024}. The introduction of a phase shift within the Bragg grating is especially important, as it creates a localized defect mode near the Bragg wavelength, enabling low-threshold and spectrally pure lasing~\cite{Ams2017}. While DFB fiber lasers operating near 2~$\mu$m have been extensively studied, the realization of monolithic waveguide DFB lasers remains challenging due to the stringent fabrication tolerances required for grating uniformity and precise phase-shift engineering~\cite{Shi:23,Kifle:19, Lancaster2015}. Ultrafast laser direct writing (ULDW) has emerged as a powerful technique for fabricating three-dimensional integrated photonic devices within transparent dielectric materials. In particular, line-by-line written waveguide Bragg gratings (WBGs) enable accurate control of grating parameters, offering a versatile platform for integrated DFB laser devices~\cite{Ams2017}. Building on high-index-contrast waveguides in fluoride glass~\cite{Fernandez:24}, we recently demonstrated third-order line-by-line gratings in this material using a 5-mm WBG as the output coupler together with an optically bonded high-reflectivity mirror, this enabled the first fully integrated Ho$^{3+}$ distributed Bragg reflector (DBR) waveguide laser, which delivered single-frequency emission at 2062.21~nm from a 12.4-mm cavity~\cite{jacob2026compact}. However, that cavity still relied on an external mirror and on its short length to enforce single-mode operation. Here, we extend this platform to demonstrate its full capability by introducing a discrete phase shift at the centre of a single continuous WBG, forming a monolithic DFB waveguide laser operating at 2~$\mu$m. Phase shifts of $3\pi$, $5\pi$, and $7\pi$ were incorporated into the gratings, and DFB lasing was achieved in the $3\pi$ phase-shifted device. The laser characteristics, including threshold, output power, and spectral performance, were experimentally investigated, and single-frequency operation was confirmed using a scanning Fabry--P\'erot interferometer.

The DFB waveguide devices were fabricated in Ho$^{3+}$-doped fluoride glass with a nominal composition of $53ZrF_4$--$22BaF_2$--$3AlF_3$--$20NaF$--$2HoF_3$ (mol\%). This glass composition was selected because of its previously demonstrated compatibility with femtosecond-laser inscription, enabling the formation of waveguides with large positive refractive-index modification and low propagation loss~\cite{Fernandez:24}. Fabrication was carried out using a Pharos femtosecond laser system (Light Conversion) operating at 1030~nm with a pulse duration of 240~fs. All structures were written with an average power of 90~mW and a repetition rate of 50~kHz while the sample was translated at 40~$\mu$m/s. A microscope objective with a numerical aperture of 0.65 was employed, with the correction collar adjusted to 500~$\mu$m to maximize the induced refractive-index change within the substrate. Waveguide formation and Bragg grating inscription were performed sequentially in a single automated writing process. The guiding structures were first produced approximately 170~$\mu$m beneath the sample surface with a nominal width of $9~\mu$m. This geometry was chosen to maintain single-mode guidance near 2~$\mu$m while providing efficient coupling to commercially available SM1950 fiber~\cite{CoherentSM1950}. Following waveguide fabrication, Bragg gratings were written directly into the same structures using a line-by-line inscription approach. The grating planes were positioned between 182 and 188~$\mu$m below the surface such that the negative index perturbation associated with the grating overlapped the waveguide core region. This spatial overlap was optimized to maximize coupling strength and enhance the resulting grating reflectivity.

\begin{figure}
\centering
\includegraphics[trim={0 0 0 0},width=8.8 cm]{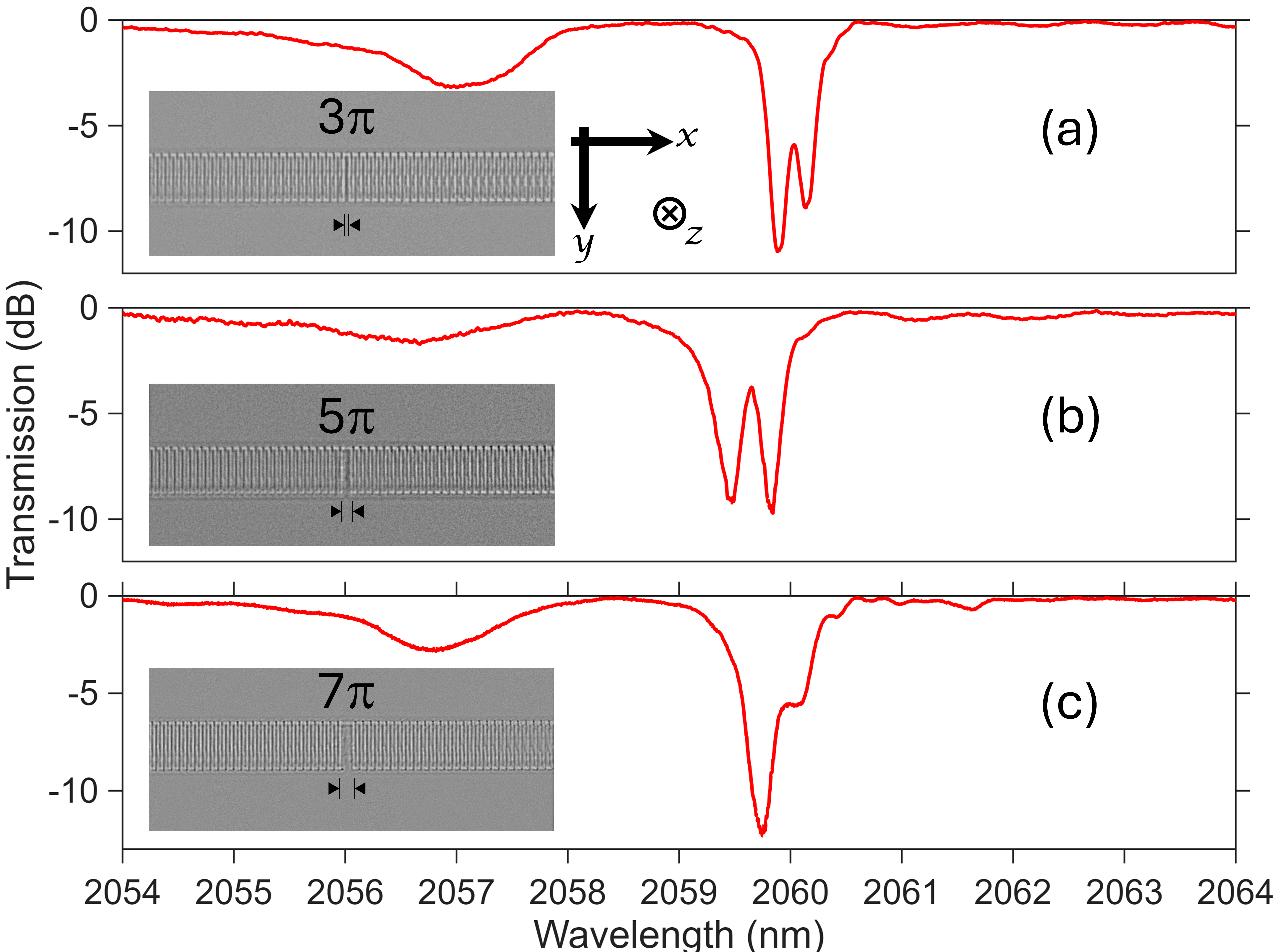}
\caption{Bright field microscope image (insets) and the corresponding transmission spectra of waveguides incorporating Bragg gratings with phase shifts of (a) $3\pi$, (b) $5\pi$, and (c) $7\pi$.
\label{Microscope}}
\end{figure}

To realize the DFB laser cavities, waveguide Bragg gratings were inscribed continuously along the entire 20-mm glass sample length. A discrete phase-shift region was incorporated at the midpoint of each grating structure such that an equal number of grating periods were present on either side of the phase-shifted section. This symmetric configuration ensured that the defect mode was positioned at the center of the resonator, providing the feedback required for single-frequency DFB operation. The gratings were designed for operation near 2060~nm using a third-order Bragg resonance, corresponding to a grating period ($\Lambda$) of 2.084~$\mu$m. Under the inscription conditions employed in this work, the minimum grating-plane feature size achievable using the line-by-line writing technique was approximately 1~$\mu$m. Consequently, implementation of a conventional $\pi$-phase shift was impractical, as the required displacement of half a grating period would result in significant overlap between adjacent grating planes due to the finite feature dimensions. To overcome this limitation, larger odd-multiple phase shifts were introduced within the grating structure. Devices incorporating phase shifts of $3\pi$, $5\pi$, and $7\pi$ were fabricated by introducing localized grating-period displacements of $3.12~\mu$m ($\frac{3\Lambda}{2}$), $5.2~\mu$m ($\frac{5\Lambda}{2}$), and $7.28~\mu$m ($\frac{7\Lambda}{2}$), respectively.

Bright-field microscope images of the phase-shifted gratings are shown along with the transmission spectra of the DFBs in Fig.~\ref{Microscope}. Within the microscope images, in contrast to the uniform grating regions, where the grating planes are separated by a constant period, the phase-shifted structures exhibit a localized displacement of the grating sequence at the center of the device. Following the phase-shift region, the grating planes resume their original periodic spacing. This localized interruption in the grating periodicity forms the phase defect required to generate the resonant DFB mode. The effect of the phase defect is evident in the transmission spectra, where a narrow resonance notch appears within the broader grating stopband. For the $3\pi$ and $5\pi$ phase-shifted gratings, the resonance notch is located precisely at the center of the stopband, indicating a well-balanced cavity. In the case of the $7\pi$ device, the notch is slightly offset from the stopband center, although it remains visible. We attribute this asymmetry to non-uniform stress accumulation induced by the unidirectional inscription process, which may introduce a slight imbalance in the effective refractive index distribution along the grating. The transmission spectra (Fig.~\ref{Microscope}) were recorded with a Yokogawa AQ6376E optical spectrum analyzer, whose $\sim$100~pm resolution limit is insufficient to resolve the narrow transmission defect precisely.

\begin{figure*}[h!]
\centering
\includegraphics[trim={0 0 0 0},width=12 cm]{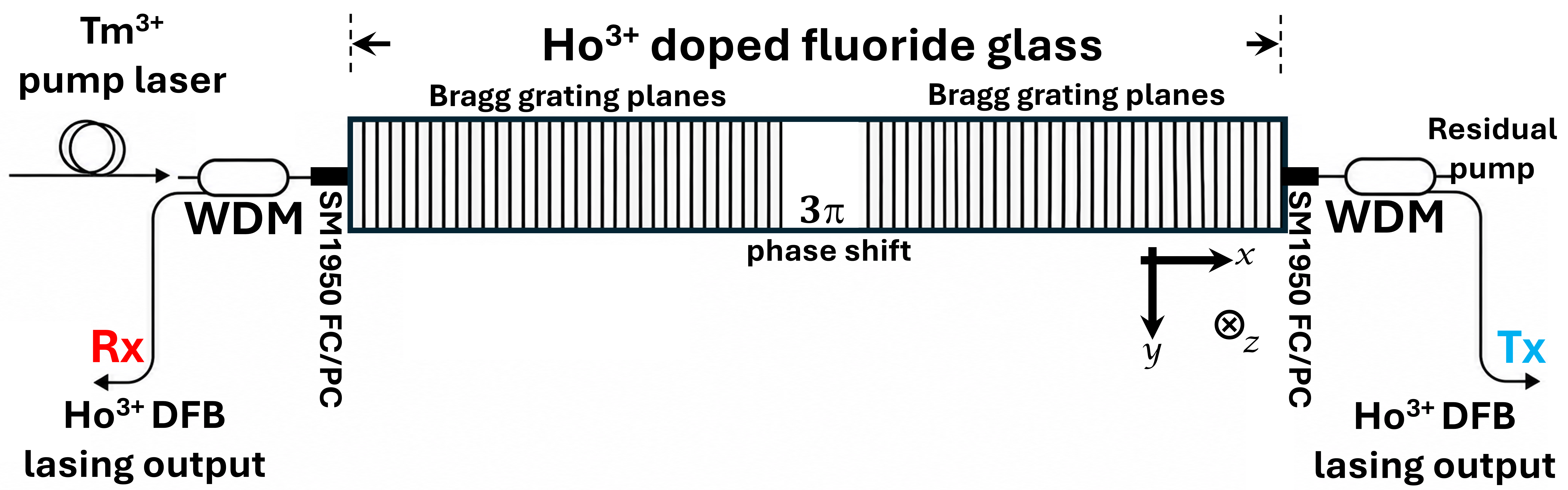}
\caption{Schematic of DFB lasing characterization. WDM-Wavelength Division Multiplexer, Rx-Reflection and Tx-Transmission.}
\label{Schematic}
\end{figure*}
\begin{figure}
\centering
\includegraphics[trim={0 0 0 0},width=8.8 cm]{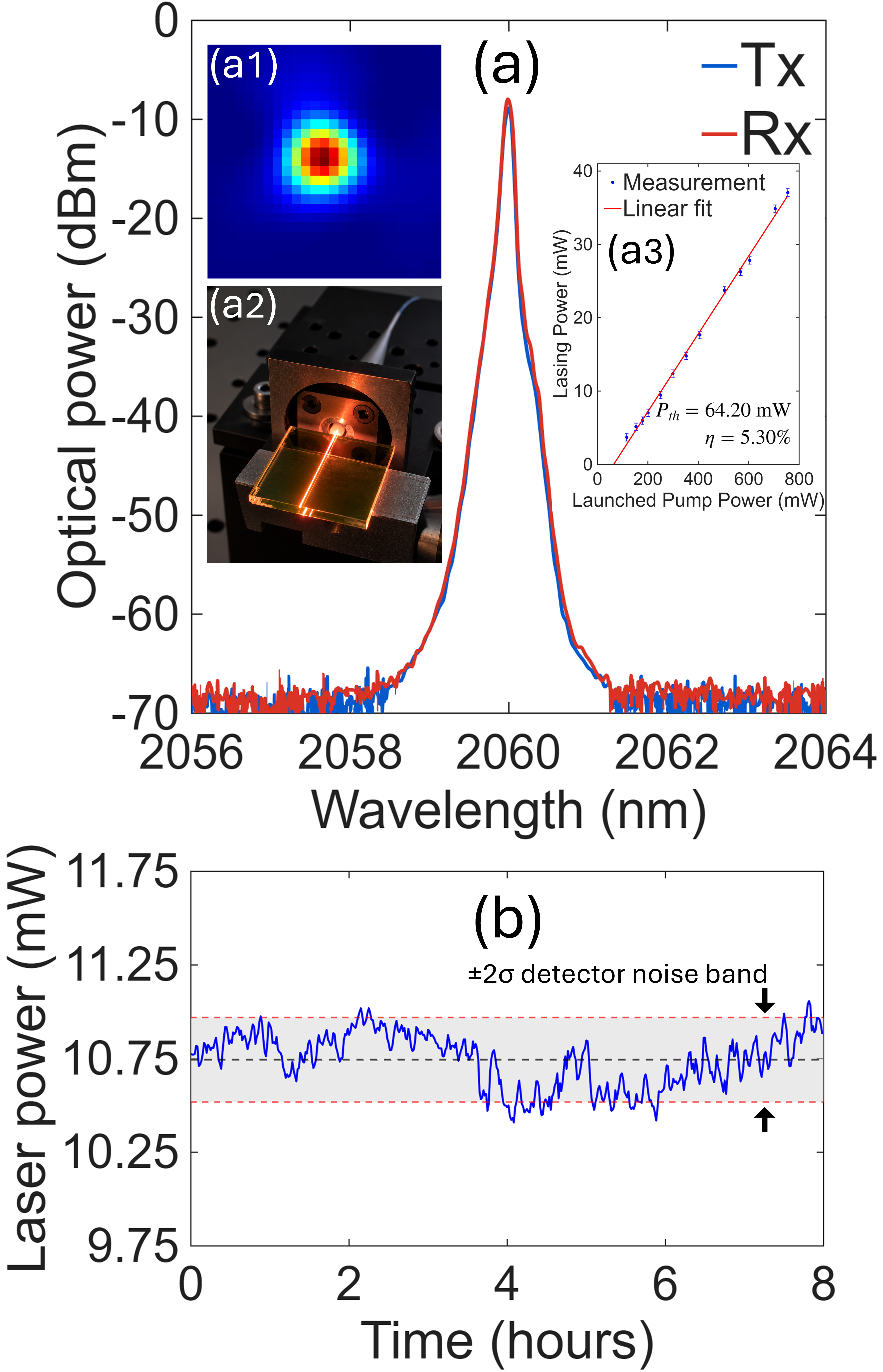}
\caption{(a) Transmission (Tx) and reflection (Rx) lasing spectra of the DFB laser. Inset \textbf{a1} shows the lasing mode profile, inset \textbf{a2} shows a photograph of the device under operation with a butt-coupled fiber input and an open output facet and inset \textbf{a3} shows the slope efficiency ($\eta$) with lasing threshold (P$_{th}$). (b) Measured output power fluctuation of the DFB laser over 8 h of continuous operation.
\label{Lasing}}
\end{figure}

As the lasing cavity was monolithically integrated within the glass substrate, the pumping and lasing characteristics were investigated using the experimental arrangement shown in Fig.~\ref{Schematic}. The laser performance was evaluated in both the transmission (Tx) and reflection (Rx) directions to assess the bidirectional operation of the fabricated DFB device, as presented in Fig.~\ref{Lasing}(a). Representative results for the $3\pi$ phase-shifted DFB are presented, while the corresponding results for the $5\pi$ and $7\pi$ structures are omitted for brevity, as they exhibit similar spectral behaviour. The $\pi$-phase-shifted defect state, positioned at the centre of the Bragg grating stopband, promotes symmetric optical feedback, resulting in nearly identical output powers from the Tx and Rx ports and demonstrating balanced bidirectional laser emission. The inset (a1) shows the near-field laser mode profile, exhibiting a circularly symmetric intensity distribution, while inset (a2) presents a photograph of the experimental setup used for transmission measurements. In this configuration, an optical fiber was butt-coupled to one facet of the sample, whereas the opposite facet was left free-space coupled, enabling direct observation of the transmitted laser output. Visible upconversion fluorescence was also observed along the excited waveguide. This emission arises from radiative transitions originating from the higher-lying $^5F_5$, $^5S_2$, and $^5F_4$ energy levels of Ho$^{3+}$, which become populated following excitation to the $^5I_7$ pump level (1945 nm). The inset (a3) illustrates the output power as a function of launched pump power, from which a slope efficiency ($\eta$) of 5.3\% and a lasing threshold power ($P_{\mathrm{th}}$) of 65~mW were determined. To assess the long-term operational stability of the device, the laser output power was continuously monitored over an 8-hour period (Fig.~\ref{Lasing}(b)). This experiment was conducted to examine potential annealing effects within the femtosecond-laser-inscribed grating structures, which could modify the grating strength and consequently influence the lasing wavelength and output power. Similar effects were reported by Duan \textit{et al.}, who observed a decrease in DFB laser output from 12~mW to nearly zero during 30 hours of continuous 976~nm pumping in Yb-doped phosphate glass, accompanied by a blue-shift attributed to photo-annealing and reduced grating index contrast, whereas a similar laser in Yb-doped silicate glass showed slight improvement due to reduced propagation loss \cite{Duan2015}. An in-depth study of the annealing effects on Bragg grating elements and their underlying physical mechanisms is presented in this work \cite{Fernandez_FBG}. By comparison, only minor fluctuations in output power were observed in our device throughout the measurement, with no sustained monotonic trend. Moreover, these fluctuations exhibited a self-recovery behavior, suggesting that they originated primarily from transient thermal effects rather than permanent modifications to the grating structure. Such thermal variations are likely attributable to the absence of active temperature stabilization of the bulk glass sample during operation.
\begin{figure}
\centering
\includegraphics[trim={0 0 0 0},width=8 cm]{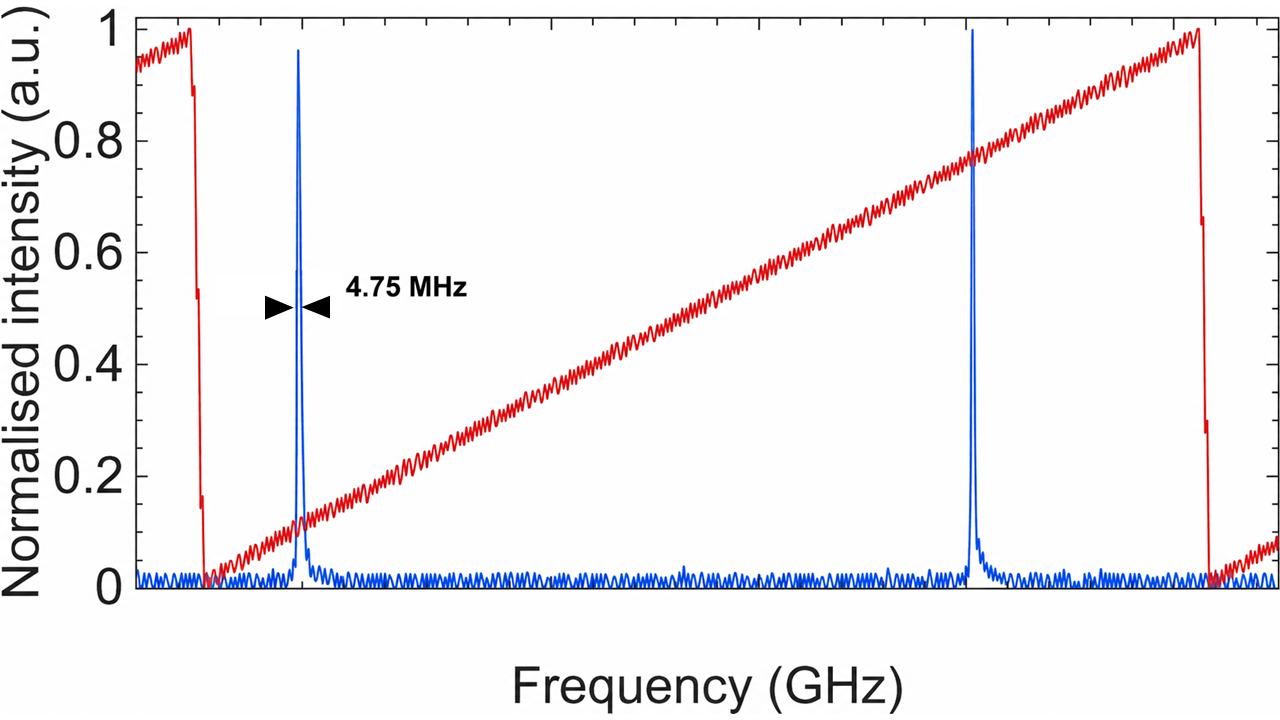}
\caption{Fabry–Pérot interferometer spectrum of the distributed Bragg reflector (DBR) laser output, measured with a free spectral range of 1.5 GHz. 
\label{FSR}}
\end{figure}

The spectral characteristics of the laser were investigated using a scanning Fabry--Pérot interferometer possessing a 1.5~GHz free spectral range and a finesse of approximately 250. The resulting transmission trace, presented in Fig.~\ref{FSR}, exhibits only one resonance peak across the entire free spectral range, indicating stable single-longitudinal-mode emission. The observed linewidth was approximately 4.75~MHz; however, this value is constrained by the instrument resolution and should therefore be regarded as the maximum measurable linewidth rather than the intrinsic laser linewidth. Throughout the measurement, no additional longitudinal modes, mode transitions, or spectral fluctuations were detected.

In conclusion, we have demonstrated a monolithic Ho$^{3+}$-doped fluoride-glass distributed feedback (DFB) waveguide laser operating in the 2~$\mu$m wavelength region based on ultrafast-laser-inscribed phase-shifted waveguide Bragg gratings. The use of line-by-line grating inscription enabled the direct implementation of discrete odd-multiple phase shifts of $3\pi$, $5\pi$, and $7\pi$, overcoming the fabrication constraints associated with a conventional $\pi$-phase shift. Experimental characterization confirmed the formation of localized defect modes within the grating stopband, with stable DFB lasing achieved from the $3\pi$ phase-shifted device. Under 1945~nm pumping, the laser exhibited a low threshold, bidirectional output with nearly equal transmission and reflection powers, and a maximum output power of 37~mW. The device also demonstrated excellent operational stability over extended continuous operation. Single-frequency performance was verified using a scanning Fabry--Pérot interferometer, with no evidence of competing longitudinal modes observed within the measurement bandwidth. These results highlight the versatility of ultrafast laser direct writing for the fabrication of integrated phase-shift-engineered DFB cavities and establish a pathway toward compact, robust, and fully integrated narrow-linewidth laser sources in the 2~$\mu$m spectral region for applications in sensing, spectroscopy, and coherent photonic systems.

\begin{backmatter}
\bmsection{Acknowledgment}
The authors acknowledge the support received from the Commonwealth of Australia through an Australian Research Council (ARC) Discovery Grant No. DP220102516 and Centre of Excellence Grant Nos. CE170100004 and CE230100016. This research was supported by the Australian Research Council Centre of Excellence in Optical Microcombs for Breakthrough Science (project number CE230100006) and funded by the Australian Government. TTF and DL acknowledge support received from Electro Optic Systems Pty. Limited.  This work was performed in part at the Opto Fab node of the Australian National Fabrication Facility supported by the Commonwealth and SA State Government. The authors acknowledge the use of facilities supported by Microscopy Australia at the Electron Microscope Unit within the Mark Wainwright Analytical Center at UNSW Sydney.

\bmsection{Data Availability Statement} 

The data that support the findings of this study are available from the corresponding author upon reasonable request.

\end{backmatter}

\bibliography{References}

\bibliographyfullrefs{References}


\ifthenelse{\equal{\journalref}{aop}}{%
\section*{Author Biographies}
\begingroup
\setlength\intextsep{0pt}
\begin{minipage}[t][6.3cm][t]{1.0\textwidth} 
  \begin{wrapfigure}{L}{0.25\textwidth}
    \includegraphics[width=0.25\textwidth]{john_smith.eps}
  \end{wrapfigure}
  \noindent
  {\bfseries John Smith} received his BSc (Mathematics) in 2000 from The University of Maryland. His research interests include lasers and optics.
\end{minipage}
\begin{minipage}{1.0\textwidth}
  \begin{wrapfigure}{L}{0.25\textwidth}
    \includegraphics[width=0.25\textwidth]{alice_smith.eps}
  \end{wrapfigure}
  \noindent
  {\bfseries Alice Smith} also received her BSc (Mathematics) in 2000 from The University of Maryland. Her research interests also include lasers and optics.
\end{minipage}
\endgroup
}{}

\end{document}